\documentclass[11pt,a4paper]{article}
\usepackage[left=15mm, top=10mm, right=15mm, bottom=20mm, nohead=true, nofoot=true]{geometry}

\usepackage[utf8]{inputenc}
\usepackage{authblk}
\usepackage{indentfirst}
\usepackage{misccorr}
\usepackage{graphicx}
\usepackage{amsmath}
\usepackage{amssymb}
\usepackage{multicol}
\usepackage{bm}
\usepackage{longtable}
\usepackage{pdflscape}
\usepackage{epstopdf}
\usepackage{multirow}
\usepackage{adjustbox}
\usepackage{amsfonts}
\usepackage{ifthen}
\usepackage{fancyhdr}
\usepackage{setspace}
\usepackage{xcolor}
\usepackage[round,authoryear,comma,sort&compress,numbers]{natbib}
\usepackage[toc,title,page]{appendix}
\usepackage[hidelinks]{hyperref}
\usepackage{url}
\usepackage{hyperref}

\hypersetup{
    colorlinks=true,
    linkcolor=green,
    citecolor=blue,
    filecolor=magenta,
    urlcolor=cyan,
    pdftitle={Sharelatex Example},
    pdfpagemode=FullScreen,
}

\fancypagestyle{plain}{\chead{\texttt{\textcolor{brown}{Communications of BAO, Vol. 73, Issue 2, 2026, pp. 456-461}}}}
\title{\textbf{Tracing Cepheid Radial Velocity Signatures through NEOWISE Mid-Infrared Light Curves in the LMC}}

\author[1]{M. Abdollahi \thanks{m.abdollahi@ipm.ir, Corresponding author}}
\author[1,2]{A. Javadi \thanks{atefeh@ipm.ir}}

\affil[1]{\scriptsize School of Astronomy, Institute for Research in Fundamental Sciences (IPM), P.O. Box 1956836613, Tehran, Iran}
\affil[2]{\scriptsize Iranian National Observatory (INO), Institute for Research in Fundamental Sciences (IPM), P.O. Box 1956836613, Tehran, Iran}

\begin{document}
\pagestyle{empty}
\newpage
\pagestyle{fancy}
\label{firstpage}
\date{}
\maketitle
\begin{abstract}
Classical Cepheids are fundamental distance indicators whose pulsation properties can be investigated through both photometric and spectroscopic observations. In this work, we explore the potential of mid-infrared light curves from the NEOWISE survey to investigate radial velocity variations in Cepheids in the Large Magellanic Cloud (LMC). Our approach takes advantage of the weaker contribution of effective temperature variations to the observed flux at infrared wavelengths, making the light curves more sensitive to changes in stellar radius. We examine the first derivatives of the W1-band (3.4 $\mu$m) light curves to investigate the radial motion of the stellar surface. We compare the first-derivative curves with the spectroscopic radial velocity measurements presented by \cite{Storm_2011_RV_integration}, which were obtained in the optical wavelength range using HARPS. The comparison shows that the W1 light-curve derivatives reproduce the general behaviour of the spectroscopic radial velocity variations, although some differences remain due to residual temperature effects and differences in the atmospheric layers sampled by photometric and spectroscopic observations. These results demonstrate the potential of mid-infrared photometry as a complementary approach to investigating Cepheid radial motions. Further studies involving larger samples and different metallicity environments will help establish the reliability of this method and explore its potential application to the Baade--Wesselink technique.
\end{abstract}


\section{Introduction}
Classical Cepheid variable stars are important primary distance indicators in astronomy. Their periodic variability arises from radial pulsations that cause their atmospheres to expand and contract, producing changes in stellar radius and effective temperature, and consequently in luminosity \citep{Carrol_2017_Stfan_law,Eddington_1917_PulsationTheroy}. These pulsations can be studied spectroscopically through Doppler shifts of absorption lines, which reveal the radial velocity variations of the stellar atmosphere \citep{Anderson_2016_RV}. After removing the systemic velocity and applying the projection factor ($p$), the observed radial velocities can be converted into pulsational velocities. Integrating these velocities over the pulsation cycle provides the corresponding changes in the stellar radius \citep{Storm_2011_RV_integration,Anderson_2024_VELOCE,Nardetto_2017_P_factor}.

The Baade--Wesselink (BW) method combines these spectroscopic measurements with photometric observations to determine Cepheid distances geometrically \citep{Baade_1926_RV,Wesselink_1946_RV}. Its fundamental principle is to compare the linear radius variation, obtained from radial velocity measurements, with the corresponding angular diameter variation, estimated using surface-brightness relations or measured directly through interferometry \citep{Storm_2011_RV_integration,Nardetto_2004_RV}. Since the linear radius ($R$) and angular diameter ($\theta$) are related through the distance ($d$),

\begin{equation}
d = \frac{2R}{\theta},
\end{equation}

their combination provides a geometric determination of the stellar distance and mean radius. The projection factor accounts for geometrical projection effects, limb darkening, and atmospheric velocity gradients between the line-forming regions and the photosphere \citep{Nardetto_2017_P_factor}.

The BW method has been progressively refined over the years through improvements in surface-brightness calibrations, the adoption of near-infrared photometry, and direct angular-diameter measurements using long-baseline interferometry. Several implementations of the BW method have been developed, including the surface-brightness (SB) and infrared surface-brightness (IRSB) methods. In particular, the use of near-infrared colours, especially $(V-K)$, has improved angular-diameter estimates by providing tighter surface-brightness relations with reduced sensitivity to interstellar reddening compared with purely optical colours \citep{Fouque_1997_SB,Storm_2011_RV_integration,Kervella_2004_SB}.

Another implementation is the CORS method, originally introduced by \cite{Caccin_1981_CORS} and further developed by \cite{Molinaro_2011_CORS}. This method combines multiband photometric observations with spectroscopic radial velocity measurements over the pulsation cycle, using surface-brightness variations and photometric colour indices to constrain the angular diameter and determine the mean stellar radius. Despite these advances, uncertainties in the projection factor, particularly its dependence on pulsation period, atmospheric velocity gradients, and the spectral lines used for radial velocity measurements, remain important sources of systematic uncertainty in BW distance determinations \citep{Nardetto_2007_P_factor,Nardetto_2017_P_factor}.

Infrared observations offer an additional opportunity to investigate these issues and potentially improve the application of the BW method. At infrared wavelengths, the emergent continuum flux becomes less sensitive to changes in effective temperature than at optical wavelengths \citep{Pejcha_2012_T_sensitivity}. Consequently, the variation in infrared flux is relatively more strongly influenced by changes in the emitting surface area, and therefore by the variation in the stellar radius \citep{Freedman_2010_LC}. This behaviour provides a useful advantage when studying the relationship between photometric variability and the physical expansion and contraction of Cepheids.

Nevertheless, the contribution of temperature variations to the infrared flux cannot be completely neglected, and its relative importance depends on the wavelength, effective temperature, and pulsation phase of the star. In addition, the wavelength-dependent formation of the emergent radiation means that observations in different photometric bands may sample different effective atmospheric depths \citep{Nardetto_2026_RV_LimbDarkening}. Therefore, combining infrared photometry with radial velocity measurements requires careful consideration of the physical regions traced by each observable. A consistent treatment of the spectroscopic and photometric measurements may provide a better understanding of the relationship between atmospheric motions and the observed changes in the stellar radius.

In this work, we investigate the potential of NEOWISE mid-infrared light curves to trace radial velocity variations in classical Cepheids in the Large Magellanic Cloud (LMC). We examine the first derivatives of the W1-band (3.4 $\mu$m) light curves, taking advantage of the relatively weaker contribution of temperature variations to the infrared flux. We compare these derivatives with the spectroscopic radial velocity measurements presented by \cite{Storm_2011_RV_integration}, obtained with HARPS at optical wavelengths, to evaluate their overall agreement and investigate possible differences. Finally, we discuss the limitations of this approach and its potential for future applications to larger samples and different metallicity environments, particularly in the context of the Baade--Wesselink method.

\section{Data: NEOWISE Observations and Survey Strategy}
The Near-Earth Object Wide-field Infrared Survey Explorer (NEOWISE) is a space-based infrared survey that provides extensive multi-epoch observations of the sky. The mission was initially launched as the Wide-field Infrared Survey Explorer (WISE) in December 2009, with the primary objective of conducting an all-sky survey at infrared wavelengths \citep{WISE_2010}. 

Following the exhaustion of its cryogenic coolant in 2011, the spacecraft was placed into hibernation. It was subsequently reactivated in 2013 under the name NEOWISE, with its scientific objectives focused primarily on the detection and characterization of near-Earth objects. Despite this change in mission objectives, the survey continued to provide valuable infrared observations of background astronomical sources, making its archive an important resource for time-domain studies of stars and other variable objects \citep{Mainzer_2014_Reactivation}.

During the NEOWISE Reactivation mission, observations were obtained simultaneously in two infrared bands, W1 and W2, centered at approximately 3.4 and 4.6~$\mu$m, respectively. The telescope operates in a scanning mode, observing the sky along great circles approximately perpendicular to the Earth--Sun direction. The spacecraft completes an orbit approximately every 95 minutes, with a scan mirror compensating for the apparent motion of the sky to prevent image smearing. Individual exposures have an effective duration of 7.7 seconds and are obtained at intervals of approximately 11 seconds \citep{Cutri_2011_wise}.

The NEOWISE survey provides nearly uniform coverage of the entire sky over a period of approximately six months. As the Earth moves around the Sun, the orientation of the scanning great circles changes, allowing the spacecraft to revisit previously observed regions. Consequently, most positions on the sky are observed at successive epochs separated by approximately six months. The number of observations increases significantly toward the ecliptic poles due to the greater overlap of successive scanning paths. This observing strategy produces groups of closely spaced measurements within each epoch, separated by relatively long intervals, providing repeated observations over an extended temporal baseline that is particularly useful for studying variable stars such as Cepheids.

The NEOWISE Reactivation survey continued until 1 August 2024, completing approximately 21.3 full-sky coverage epochs over its 10.6 years of operation. The final data release includes observations obtained in both W1 and W2 throughout the reactivation period. The resulting archive contains approximately 26.9 million sets of single-exposure images and nearly 199 billion extracted source detections \citep{NEOWISE_2024_FinalRelease}.

\begin{figure}
        \vspace{1cm}
        \centering
        \includegraphics[width=0.85\linewidth]{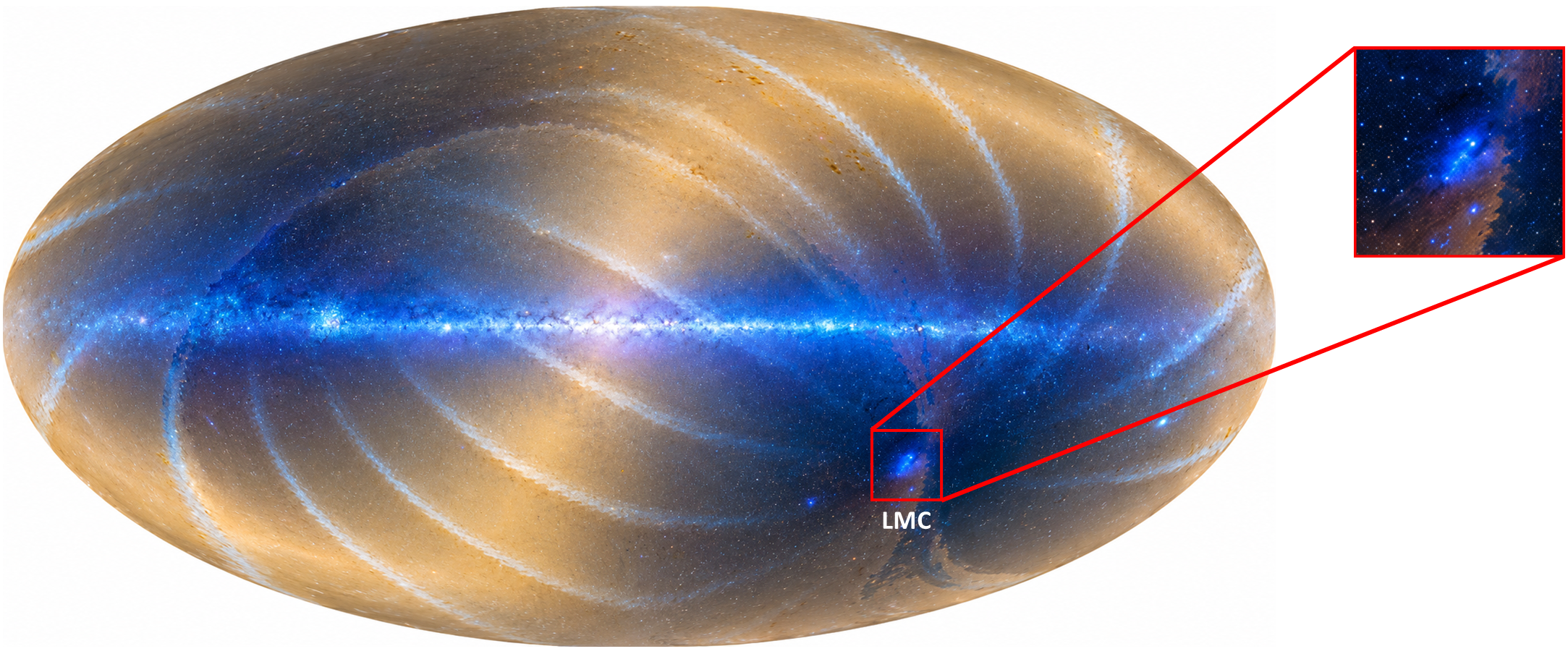}
        \caption{Hammer–Aitoff equal-area projection of the WISE All-Sky Data Release intensity images in Galactic coordinates, with the Milky Way plane running horizontally. The red box marks the Large Magellanic Cloud (LMC), located near the South Ecliptic Pole, where WISE achieved particularly high observational coverage due to its scanning strategy. Adapted from the \href{https://irsa.ipac.caltech.edu/data/WISE/docs/release/All-Sky/expsup/sec6_2.html}{WISE All-Sky Data Release Explanatory Supplement}.}
        \label{fig:NEOWISE_LMC}
\end{figure} 

\begin{figure}[!t]
    \centering
    \vspace{0.1cm}
    \includegraphics[width=0.75\textwidth]{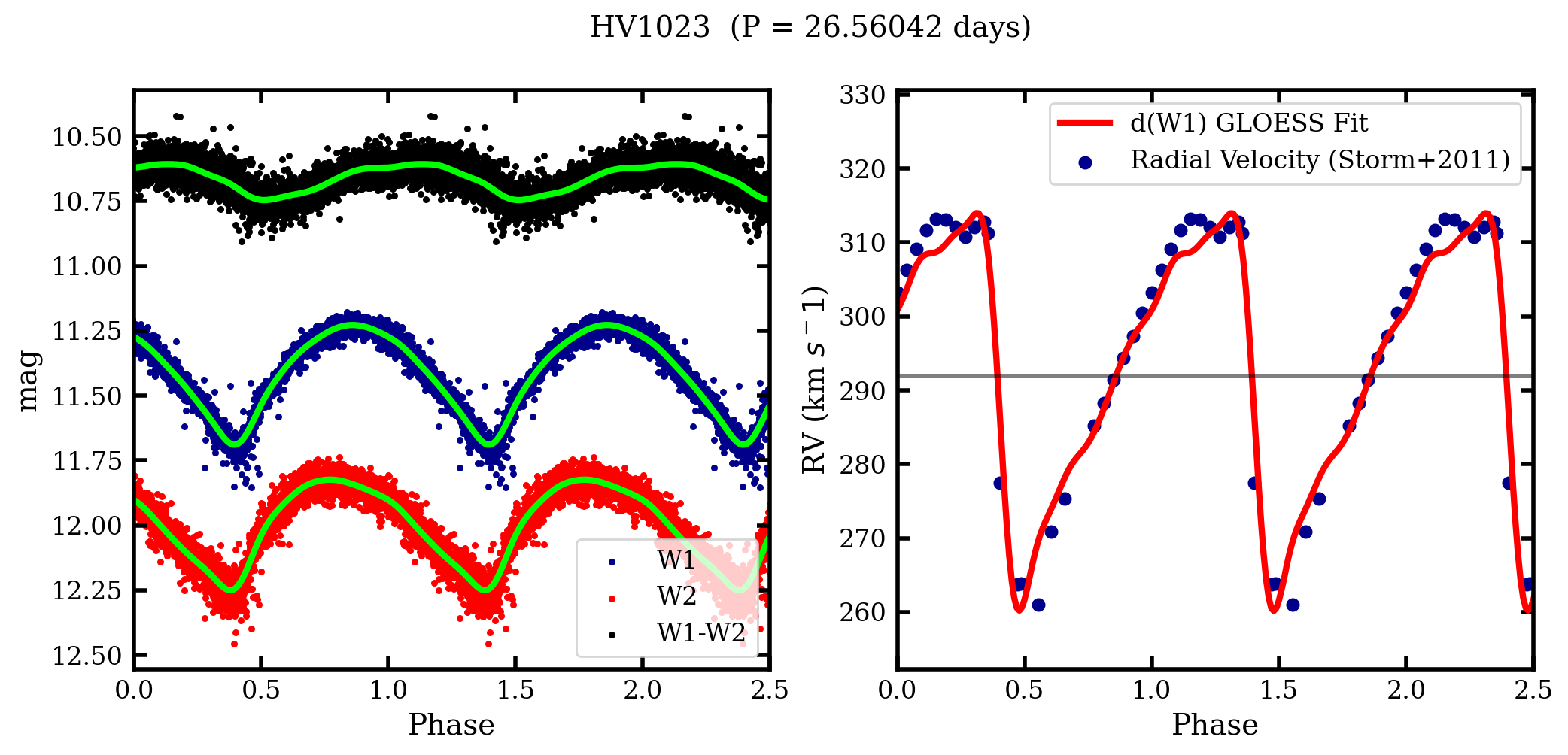}
    \includegraphics[width=0.75\textwidth]{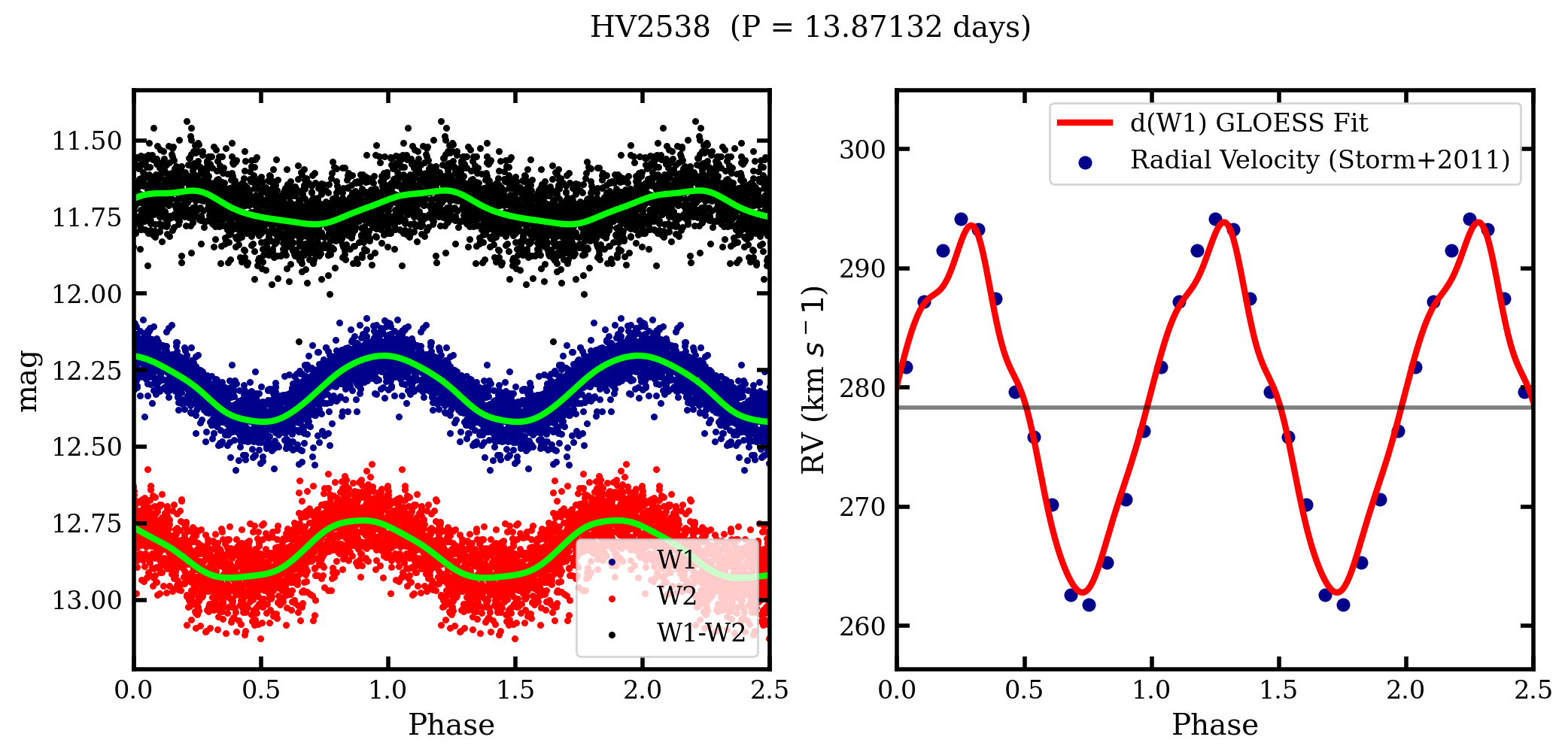}
    \caption{Comparison of the NEOWISE mid-IR light curves and the W1 derivative with radial velocity measurements for two LMC Cepheids: HV1023 and HV2538. The left panels show the observed W1 and W2 light curves and the corresponding W1$-$W2 color curves, together with their GLOESS fits. The right panels compare the first derivative of the W1 GLOESS fit with the radial velocity measurements from \cite{Storm_2011_RV_integration}. The two curves show good overall agreement in their variations, although some discrepancies remain, particularly around the extrema. These differences may partly arise from the residual contribution of effective temperature variations to the infrared flux, as well as from differences between the spectroscopic and photometric observations, particularly the wavelengths and atmospheric layers probed by each.}
     \label{fig:W1_RV_Comparison}
\end{figure}

The temporal sampling of the survey depends strongly on ecliptic latitude. Since the Large Magellanic Cloud (LMC) is located relatively close to the south ecliptic pole, its stellar population benefits from particularly dense observational coverage (Figure~\ref{fig:NEOWISE_LMC}). As a result, the LMC Cepheids in our sample have more than 800 individual measurements per star in both W1 and W2, as shown in the left panels of Figure~\ref{fig:W1_RV_Comparison}. This extensive coverage allows the pulsation cycles to be sampled repeatedly across multiple observing epochs, providing well-defined infrared light curves.

To characterize the light-curve variations and determine reliable intensity-mean magnitudes, we apply the Gaussian-windowed LOcal regrESSion (GLOESS) method, introduced by Barry F. Madore. GLOESS uses locally weighted polynomial regression to fit smooth curves to the phase-folded photometric observations while accounting for their individual uncertainties \citep{Persson_2004_nearIR,Monson_2017_RRL}. The intensity-mean magnitudes are then calculated by averaging the fluxes derived from the fitted light curves over a complete pulsation cycle. This approach not only reduces the effects of random-phase sampling and individual photometric uncertainties but also provides uniformly sampled light curves that can be used in subsequent analyses, such as calculating the first derivative of the W1 light curve for comparison with radial velocity measurements, as discussed in the next section.

\section{Method: Radial Velocity Variations from Infrared Light Curves}

The method adopted in this work takes advantage of the relatively greater sensitivity of infrared flux to stellar radius variations compared with effective temperature changes. The monochromatic flux received from a Cepheid can be approximated by

\[
F_\lambda(\phi)\propto R(\phi)^2 B_\lambda[T_{\rm eff}(\phi)],
\]

where (R) is the stellar radius and ($B_\lambda(T_{\rm eff})$) is the Planck function. As mentioned before, at infrared wavelengths, the temperature contribution is relatively weaker, making the observed flux variations more sensitive to changes in stellar radius.

Neglecting the temperature contribution as a first-order approximation, the relationship between infrared magnitude and stellar radius becomes ($m_\lambda\propto-5\log_{10}R$). Since the radial velocity is defined as the time derivative of the stellar radius, the pulsation period (P) relates it to the phase derivative of the infrared magnitude as

\[
\boxed{
v_r(\phi)\simeq
-\frac{R(\phi)\ln 10}{5P}
\frac{dm_\lambda(\phi)}{d\phi}
}
\]

where ($\phi$) is the pulsation phase expressed in cycles. This relation provides an approximate means of estimating radial velocity variations from infrared light curves, complementing spectroscopic measurements, particularly at phases with insufficient spectroscopic coverage.

As illustrated in Figure~\ref{fig:W1_RV_Comparison}, we applied this approach to the W1 light curves, since the W2 band can be affected by CO absorption around $4.6\,\mu\mathrm{m}$. This effect, which is particularly relevant for Cepheids, has been investigated by \cite{Scowcroft_2016_CO} and is further explored in Abdollahi et al. (in preparation). Therefore, we use the first derivative of the W1 light curve to estimate the corresponding radial velocity variations.

We compare the first derivative of the W1 light curve with the spectroscopic radial velocity measurements presented by \cite{Storm_2011_RV_integration}. As discussed earlier, the measured radial velocity can depend on the atmospheric layers sampled by the spectral lines, which may differ depending on the wavelength range and the properties of the lines used. The measurements reported by \cite{Storm_2011_RV_integration} were obtained with HARPS in the optical wavelength range, whereas W1 probes the mid-infrared. This difference in wavelength coverage may affect the comparison, as the photometric and spectroscopic observations may trace different atmospheric layers. The extent of this effect, along with its implications for the comparison, will be investigated in future work.

The first derivative of the W1 light curve varies around zero and has a smaller amplitude compared with the radial velocity measurements presented by \cite{Storm_2011_RV_integration} for these stars. To facilitate comparison with the spectroscopic measurements, we apply a scaling factor to match the amplitudes of the two curves and introduce a phase shift to account for their phase difference. The dependence of these two parameters on stellar properties, particularly the pulsation period and metallicity, will be investigated in future work. Establishing such relationships may eventually allow radial velocity variations to be reconstructed directly from infrared photometric observations.

To sum up, the first derivative of the W1 light curve reproduces the overall behaviour of the spectroscopic radial velocity curve, although some discrepancies remain, particularly around the extrema. These differences may partly arise from the residual contribution of effective temperature variations to the infrared flux, as well as from differences in the atmospheric layers sampled by photometric and spectroscopic observations. Nevertheless, the overall agreement highlights the potential of densely sampled mid-infrared photometry as a complementary tool for investigating Cepheid radial motions. Further studies involving larger samples and different metallicity environments will help assess the reliability of this approach and its potential contribution to the Baade--Wesselink method.

\section{Conclusion}

In this work, we explored the potential of densely sampled NEOWISE mid-infrared light curves for investigating radial velocity variations in Cepheids. The extensive temporal coverage of the LMC sample, owing to the LMC's location near the ecliptic pole, enabled us to construct well-defined light curves and examine their first derivatives throughout the pulsation cycle. Comparison with spectroscopic radial velocity measurements shows that the derivatives of the W1 light curves reproduce the general behaviour of the spectroscopic radial velocity curves. These results highlight the potential of densely sampled mid-infrared observations as a complementary source of information for studying Cepheid atmospheric motions.

However, further investigations are needed to assess the reliability of this method and its dependence on stellar properties, particularly pulsation period and metallicity, which may influence the scaling factor and phase shift. Applying the method to larger samples of Cepheids in the SMC and the Milky Way would allow us to explore these dependencies across a wider range of stellar properties and metallicities.

In addition, investigating the differences between the photometric and spectroscopic curves, including the effects of wavelength-dependent atmospheric variations, will be important for understanding the limitations of this approach. Establishing systematic relationships between the scaling factor, phase shift, and stellar properties may eventually enable the reconstruction of radial velocity curves from infrared photometric observations alone.

Future spectroscopic and spectrophotometric surveys could play an important role in these investigations. In particular, combining infrared photometric observations with spectroscopic radial velocity measurements from facilities such as 4MOST would provide an opportunity to test the method using larger samples of Cepheids with different stellar properties. Meanwhile, time-series spectrophotometric observations from SPHEREx could offer further insight into phase-dependent spectral variations, helping to disentangle the contributions of temperature changes and molecular absorption to the observed infrared flux. Combining these complementary observations could establish a more reliable connection between infrared light-curve variations and stellar radial motions, thereby helping to identify the limitations of the method and assess its potential for application to the Baade--Wesselink technique.

\section*{Acknowledgment}
We gratefully acknowledge \textbf{Barry F. Madore} and \textbf{Wendy L. Freedman} for proposing the original idea for this review and for their valuable guidance, constructive comments, and insightful discussions during its preparation.

\scriptsize
\bibliographystyle{ComBAO}
\nocite{*}
\bibliography{references}

\end{document}